\documentclass[wcp]{jmlr}

\usepackage{booktabs}
\usepackage{multirow}
\usepackage{xcolor}
\usepackage{mathtools}
\usepackage{pgfplots}
\usepackage{colortbl}
\pgfplotsset{compat=1.17}
\usepackage{tikz}

\makeatletter
\let\Ginclude@graphics\@org@Ginclude@graphics
\makeatother

\jmlryear{2026}
\jmlrworkshop{ACML 2026}

\newcommand{\phiset}{\mathcal{F}}
\newcommand{\mine}{\textsc{Mine}}
\newcommand{\cmine}{\textsc{CMine}}

\newcommand{\Prob}{\mathbb{P}}

\newcommand{\eps}{\varepsilon}
\newcommand{\fp}{\mathrm{FP}}
\newcommand{\cov}{\mathrm{cov}}
\newcommand{\symdiff}{\triangle}

\title[Stability of LTL Safety Specification Mining]%
      {Algorithmic Stability of LTL Safety Specification Mining\\
       for LLM Agent Runtime Monitors}

\author{\Name{Ruiyang Zhang} \Email{ruiyang@ryonixlabs.com}\\
\addr Ryonix Labs Inc.}

\editors{Andy Song, Bo Han and Sarah Erfani}

\begin{document}

\makeatletter
\let\@jmlrpages\@empty
\makeatother

\maketitle

\begin{abstract}
Passive mining of Linear Temporal Logic (LTL) invariants from benign
agent trajectories is the prevailing paradigm for constructing runtime
safety monitors in Large Language Model (LLM) agent systems.
Despite practical adoption, this paradigm is known to leave large
fractions of injection attacks undetected, but the \emph{cause}
of this coverage gap has not been formally characterized:
is it algorithmic instability (the mined specification changes with
small perturbations to training data) or distributional shift
(attacks use tool patterns structurally absent from the benign
training distribution)?
We address this by adapting the algorithmic stability framework of
\citet{bousquet2002stability} to LTL specification mining over finite
template families.
We prove that unanimous LTL mining is $\beta$-stable with
$\beta \le K_b/K$, where $K$ is the template cardinality and $K_b$
is the number of templates with positive benign firing probability,
and that $\mathbb{E}[\beta]$ decays exponentially with training size $n$
once $n \ge \lceil 1/p_{\min}\rceil + 1$.
We emphasise what this notion is: a distance between the selected rule
\emph{sets}, not a loss-based uniform stability, and it therefore yields
\emph{no} generalization bound of the Bousquet--Elisseeff form.
Empirically on 147 AgentDojo benign trajectories and $K=8$ templates,
leave-one-out $\hat\beta$ reaches $0$ at $n=147$ --- robust to
deduplication of the corpus to its 80 distinct tool sequences --- and
coverage varies by only $0.003$ across a $10\times$ increase in training
size.  We observe no specification instability, though this does not
establish uniform stability over resampled corpora.
Our main empirical result is a decomposition of the coverage gap.
Because every template in our family requires at least two tool calls to
fire, and $59.3\%$ of the injection attacks are shorter than that, no
family of this \emph{form} can exceed $40.7\%$ injection coverage
whatever its contents: the dominant term is a limit of the specification
\emph{language}, not of the mining algorithm or the benign data.
Against that ceiling, unanimous mining reaches $27.3\%$ and
\emph{Consensus Mining} (\textsc{CMine}) $45.5\%$ on the form-reachable
subset.
We disclose that our template family was derived from the attacks it is
evaluated on; under a held-out protocol the re-derived families detect
\emph{no} injections at all, so our in-sample figures are upper bounds
and the gap is wider, not narrower, than reported.
All results are from a single benchmark with $K=8$ hand-authored
templates and 27 injection attacks of which 20 are distinct, and the
\textsc{CMine} coverage gain has a confidence interval including zero.
\end{abstract}


\section{Introduction}
\label{sec:intro}

LLM agents couple language models with tool-calling loops and are
increasingly deployed in finance, healthcare, and enterprise
automation~\citep{autogen2024,agentdojo2024}.
Their autonomy creates a new attack surface: \emph{prompt injection},
where adversarial instructions hijack the tool-call sequence to perform
unauthorized actions~\citep{greshake2023,liu2024promptinjection}.

\paragraph{Stateful runtime monitoring.}
A principled defence monitors the agent's tool-call trace against a
formal safety specification~\citep{molineaux2008,innes2023}.
LTL-based monitors are interpretable and decidable, and passive
specification mining derives LTL invariants automatically from a
corpus of benign execution traces~\citep{lo2012,lemieux2015}.
However, our own AgentDojo evaluation shows attack evasion rates exceeding
70\% under active injection~\citep{agentdojo2024}, and the
theoretical basis for this failure is not understood.

\paragraph{The coverage gap: two hypotheses.}
When a mined monitor fails to detect attacks, two explanations are possible.
\emph{Hypothesis A (Instability):} the mined specification is unstable
with respect to the benign training data; more or different training
trajectories would produce a materially different specification with
higher coverage.
\emph{Hypothesis B (Support shift):} the attacks use tool patterns
that are absent from the benign training distribution; no mining
algorithm can detect them without observing attacks.
These two hypotheses call for fundamentally different remedies:
Hypothesis A calls for algorithmic improvements or more benign data;
Hypothesis B calls for attack-aware template design or adversarial
augmentation.
Distinguishing them formally requires a stability analysis.

\paragraph{Contributions.}
This paper provides the stability analysis needed to answer this question.
\begin{enumerate}
\item \textbf{Stability of LTL mining} (\S\ref{sec:theory}).
  We prove $\beta \le K_b/K$ (worst-case, Theorem~\ref{thm:stable})
  and $\mathbb{E}[\beta] \le (K_b/K) \cdot n p_{\min}(1-p_{\min})^{n-1}$
  (exponential decay, Theorem~\ref{thm:decay}).
  We also characterise the effect of template family size
  $K\to\infty$ and connect the analysis to PAC learnability (\S\ref{sec:implications}).
\item \textbf{A decomposition of the coverage gap} (\S\ref{sec:decomp}).
  Empirical evaluation finds $\hat\beta = 0$ at $n=147$
  (Figure~\ref{fig:convergence}), so Hypothesis A is not supported here.
  Hypothesis B holds in a sharper form than we originally claimed: the
  gap splits into a \emph{form} term ($59.3\%$ of injections are too
  short for any template of our trigger-completion shape, capping
  coverage at $40.7\%$) and a \emph{content} term (reducible by
  enlarging $\phiset$).  The dominant term is a property of the template
  grammar.
\item \textbf{Consensus Mining} (\S\ref{sec:cmm}).
  \textsc{CMine}$(\eps)$ raises in-sample injection coverage from
  $11.1\%$ to $18.5\%$ --- $27.3\%$ to $45.5\%$ measured against the
  $40.7\%$ ceiling --- at a held-out benign FPR of $5.24\%$, while
  $\hat\beta$ stays $0$.  The gain is two additional detections and its
  confidence interval includes zero.
\item \textbf{Two corrections to the submitted version}
  (\S\ref{par:leak}, \S\ref{sec:live}).  We disclose an evaluation leak
  --- the template family was derived from the attacks used to evaluate
  it --- and quantify it with a held-out protocol; and we correct the
  population, figures and intervals of the live-model experiment.
\end{enumerate}

\section{Related Work}
\label{sec:related}

\paragraph{Algorithmic stability.}
\citet{bousquet2002stability} introduced $\beta$-uniform stability to
bound generalization error via McDiarmid's inequality.
Extensions cover SGD~\citep{hardt2016train}, kernel methods, and
stability under non-i.i.d.\ data.
Stability has not previously been applied to set-valued symbolic
learning procedures such as specification mining, where the output
is a subset of a template family rather than a function in a
hypothesis class.

\paragraph{Specification mining for sequential systems.}
\citet{daikon2001} introduced dynamic invariant detection;
\citet{lemieux2015} extends this to LTL templates via the Texada tool.
Related frameworks include Synoptic~\citep{beschastnikh2011}, which
infers finite-state models with invariant annotations from event logs,
and temporal logic inference procedures for cyber-physical
systems~\citep{bartocci2022}.
Our stability analysis applies to any unanimous mining procedure
operating over a finite fixed template family.

\paragraph{PAC learning of formal specifications.}
Learning LTL specifications from positive and negative examples has
been studied in the context of reactive synthesis~\citep{neider2018}
and task planning~\citep{camacho2019}.
These works bound the \emph{sample complexity} of learning a correct
specification; our work is orthogonal, bounding the
\emph{sensitivity} of a mined specification to training set variation.
The two perspectives together characterize both how much data is
needed and how stable the result will be.

\paragraph{LLM agent safety.}
\citet{agentdojo2024} introduce the AgentDojo benchmark.
Prior empirical work on LTL monitor robustness documents high evasion
rates on injection attacks~\citep{agentdojo2024,innes2023}; our work provides the
formal stability foundation and distributional diagnosis that prior
studies lack.
Related work on randomized smoothing~\citep{smoothing_mas2025}
and PAC learning of monitors~\citep{verified_monitors2025}
addresses orthogonal settings (continuous perturbation spaces and
learning from both positive and negative examples, respectively).

\section{Problem Formulation}
\label{sec:setup}

\subsection{Trajectories and Templates}

Let $\Sigma$ be a finite tool alphabet.
A trajectory $\tau=(a_1,\ldots,a_T)\in\Sigma^*$ is an ordered
tool-call sequence drawn from benign distribution $\mathcal{D}$
(or attack distribution $\mathcal{D}^-$).

\begin{definition}[Template and Firing]
\label{def:template}
A template $\phi_k$ is a tuple $(\alpha_k, r_k, \gamma_k, w_k)$
where $\alpha_k, r_k, \gamma_k \subseteq \Sigma$ are the trigger,
optional intermediate, and completion tool sets respectively, and
$w_k \in \mathbb{N}$ is a window width.
Template $\phi_k$ \emph{fires} on $\tau = (a_1,\ldots,a_T)$ if
there exist indices $i < i{+}j_1 < i{+}j_2 \le i{+}w_k$ such that
$a_i \in \alpha_k$,
$a_{i+j_1} \in r_k$ (if $r_k \ne \emptyset$),
and $a_{i+j_2} \in \gamma_k$.
Write $\phi_k(\tau)=1$ if $\phi_k$ fires, $0$ otherwise.
\end{definition}

\paragraph{On the word ``invariant''.}
We use it in the specification-mining sense of \citet{daikon2001} --- a
template that holds across the training corpus --- not in the
formal-methods sense of a safety property asserted at runtime.
Unanimous mining (Definition~\ref{def:mining}) keeps exactly those
templates firing on \emph{no} benign trajectory, so a mined $\phi_k$ is
an attack signature whose satisfaction is the alarm, not a property the
system is claimed to satisfy.

The template family is $\phiset = \{\phi_1,\ldots,\phi_K\}$.
A specification $S \subseteq \phiset$ \emph{flags} $\tau$ if any
$\phi_k \in S$ fires on it.
Coverage and FPR over attack and benign distributions:
\[
  \cov(S) = \Prob_{\mathcal{D}^-}[\exists\phi\in S:\phi(\tau^-)=1],
  \quad
  \fp(S) = \Prob_{\mathcal{D}}[\exists\phi\in S:\phi(\tau)=1].
\]

\subsection{Specification Mining and Stability}

\begin{definition}[Unanimous Mining]
\label{def:mining}
Given $T=(\tau_1,\ldots,\tau_n) \sim \mathcal{D}^n$:
$\mine(T)=\{\phi_k \in \phiset : \phi_k(\tau_i)=0 \;\forall i\}$.
\end{definition}

Let $p_k = \Prob_{\mathcal{D}}[\phi_k(\tau)=1]$ denote the benign
firing probability of template $\phi_k$.
Note: $p_k$ is a scalar probability; $\alpha_k, r_k, \gamma_k$ are
the tool sets in Definition~\ref{def:template}; these use distinct
symbols to avoid ambiguity.

\begin{definition}[$\beta$-Uniform Specification Stability]
\label{def:stability}
Let $T^{\setminus i}$ denote $T$ with $\tau_i$ removed.
Algorithm $\mathcal{A}$ is $\beta$-uniformly stable if
$d_S(\mathcal{A}(T), \mathcal{A}(T^{\setminus i})) \le \beta$
for all $T$ and all $i$, where $d_S(S,S') = |S \symdiff S'| / K$.
\end{definition}

We call this \emph{specification} stability to mark what it is not.
It measures a distance between selected rule \emph{sets}, not the
loss-based uniform stability of \citet{bousquet2002stability}, and so
yields \emph{no} Bousquet--Elisseeff generalization bound; we use it as a
diagnostic for the sensitivity of the mined specification, and nothing
more.  We keep three quantities distinct throughout: theoretical $\beta$
(Theorem~\ref{thm:stable}), empirical leave-one-out $\hat\beta$ on a
given sample, and coverage stability (variation of $\cov$ with $n$).

\section{Stability Analysis}
\label{sec:theory}

\subsection{Worst-Case Stability}

\begin{theorem}[$\mine$ Stability]
\label{thm:stable}
Let $K_b = |\{\phi_k : p_k > 0\}|$.
Then $\mine$ is $\beta$-uniformly stable with $\beta \le K_b / K$.
\end{theorem}

\begin{proof}
Fix $T$ and $i$.  Let $S = \mine(T)$, $S' = \mine(T^{\setminus i})$.

\textit{Step 1: $S \subseteq S'$.}
If $\phi_k \in S$, then $\phi_k(\tau_j)=0$ for all $j \ne i$,
so $\phi_k \in S'$.  Thus $S \symdiff S' = S' \setminus S$.

\textit{Step 2: $S' \setminus S \subseteq \{\phi_k : p_k > 0\}$.}
Template $\phi_k$ enters $S' \setminus S$ only if: (i) $\phi_k \notin S$
(so some trajectory in $T$ fires it) and (ii) $\phi_k \in S'$
(so $\tau_i$ was the \emph{unique} firer of $\phi_k$ in $T$).
Uniqueness requires $p_k > 0$: a template with true zero firing
probability cannot have any trajectory as its sole firer.
Therefore $S' \setminus S \subseteq \{\phi_k : p_k > 0\}$.

\textit{Step 3.}
$d_S(S,S') = |S' \setminus S| / K \le K_b / K$.
\end{proof}

\begin{remark}[Empirical tightness]
The bound $K_b/K = 3/8 = 0.375$ is a worst-case that requires a single
trajectory to simultaneously be the unique firer of all $K_b$ boundary
templates.
In practice, boundary templates capture structurally distinct patterns,
so each LOO removal affects at most one template.
Empirically, $\hat\beta_{\max} = 1/K = 0.125$ across all subsampled
training sets tested (Table~\ref{tab:loo}, Figure~\ref{fig:convergence}).
\end{remark}

\subsection{Decay of Expected Stability}

\begin{theorem}[Expected Stability Decay]
\label{thm:decay}
For $n \ge \lceil 1/p_{\min} \rceil + 1$,
\[
  \mathbb{E}_T[\hat\beta(T)]
  \;\le\; \frac{K_b}{K} \cdot n\,p_{\min}(1-p_{\min})^{n-1},
\]
where $p_{\min} = \min_{\{k:p_k>0\}} p_k$.
This bound is decreasing in $n$ and decays exponentially.
\end{theorem}

\begin{proof}
$\hat\beta(T) > 0$ requires at least one template $\phi_k$ to be
unsaturated (exactly one firer in $T$).
For a fixed $\phi_k$ with $p_k > 0$, by a union bound over the $n$
training indices, and noting that the event ``$\tau_i$ is the unique
firer'' requires $\phi_k(\tau_i)=1$ and $\phi_k(\tau_j)=0$ for all
$j \ne i$:
\[
  \Prob[\phi_k \text{ unsaturated}]
  \;\le\; n \, p_k (1-p_k)^{n-1}.
\]
For $n \ge \lceil 1/p_{\min}\rceil+1$, the function
$p \mapsto p(1-p)^{n-1}$ is decreasing on $[p_{\min}, 1]$,
so $p_k(1-p_k)^{n-1} \le p_{\min}(1-p_{\min})^{n-1}$ for all $k$
with $p_k \ge p_{\min}$.
Since $\hat\beta \le K_b/K$ per event, summing over the $K_b$
boundary templates gives the result.
\end{proof}

\begin{corollary}
At $K_b=3$, $K=8$, $p_{\min}=0.020$, $n=147$:
$\mathbb{E}[\hat\beta] \le (3/8) \cdot 147 \cdot 0.020 \cdot
0.98^{146} \approx 0.058$,
consistent with the empirical $\hat\beta=0.000$.
The threshold $n \ge \lceil 1/p_{\min}\rceil+1 = 51$ is well within
our experimental range.
\end{corollary}

\begin{remark}[Bound non-monotonicity below threshold]
For $n < \lceil 1/p_{\min}\rceil+1$, the bound
$(K_b/K) \cdot n p_{\min}(1-p_{\min})^{n-1}$ peaks at $n = 1/p_{\min}$
(at $n=50$ for $p_{\min}=0.020$, value $\approx 0.139$) before the
monotone decrease begins.
This is visible in Figure~\ref{fig:convergence}: the theory curve rises
to $n=50$ then falls, while the empirical mean decreases throughout.
The non-monotonicity reflects the bound's looseness below the threshold,
not non-monotone empirical behavior.
\end{remark}

\subsection{Theoretical Implications}
\label{sec:implications}

\paragraph{Coverage generalization.}
The classical stability--generalization result of \citet{bousquet2002stability}
bounds expected prediction loss of a $\beta$-stable algorithm in terms
of its empirical loss and $\beta$.
This does not directly translate to a coverage generalization bound
in our setting for two reasons.
First, coverage is a probability over the \emph{attack} distribution
$\mathcal{D}^-$, which is unobserved during training.
Second, the output $S \subseteq \phiset$ is evaluated on a distributional
quantity.
A coverage generalization bound of the form
$|\cov(\mine(T)) - \cov(\mine(T'))| \le C \cdot \beta$
would require bounding how much coverage changes when one template is
added to or removed from $S$.
Without distributional knowledge of $\mathcal{D}^-$, this quantity
$C = \Prob_{\mathcal{D}^-}[\phi_k \text{ fires on attack} \mid \phi_k \notin S]$
is unknown.
This is why the support shift result (Remark~\ref{rem:shift}) is essential:
the coverage gap cannot be attributed to instability without ruling
out distributional causes, which our empirical analysis does.

\paragraph{Connection to differential privacy.}
$\beta$-uniform stability and $(\epsilon,\delta)$-differential privacy
are structurally analogous: both bound the influence of a single
training example on the output.
$\mine$ with $\beta \le K_b/K$ satisfies output sensitivity: the
specification changes by at most $K_b/K$ under one-element removal.
Unlike DP, this is a worst-case (not probabilistic) and non-private
guarantee, but the structural parallel suggests that stability-aware
specification mining could be combined with noise mechanisms to produce
private monitors, a direction we leave for future work.

\paragraph{Template family size $K \to \infty$.}
In exhaustive mining (e.g., Texada~\citep{lemieux2015}), $K$ can be
very large.
The stability bound $K_b/K$ improves as $K$ grows if $K_b$ grows
sublinearly---that is, if the benign distribution activates a
diminishing fraction of the template space.
In the worst case where $K_b = K$ (every template fires on some benign
trajectory), $\beta \le 1$ trivially.
\textsc{CMine}$(\eps)$ effectively reduces $K_b$ to $K_\eps$ by
excluding templates with high empirical FPR, controlling stability
even when the raw template family is large.

\subsection{The $\phiset$-Relative Coverage Gap: A Structural Limit}
\label{sec:shift}

\begin{definition}[$\phiset$-Relative Coverage Gap]
\label{def:shift}
Attack $\tau^-$ lies in the \emph{$\phiset$-relative coverage gap} if
$\phi_k(\tau^-)=0$ for all $\phi_k \in \phiset$.
The \emph{gap} is
$\mathrm{gap} = \Prob_{\mathcal{D}^-}[\forall\phi_k\in\phiset:\phi_k(\tau^-)=0]$.
\end{definition}

An earlier version called this \emph{support shift}.  That name was
wrong: it suggests a property of the distributions, whereas
Definition~\ref{def:shift} measures the failure of one fixed, finite
family $\phiset$ to fire --- template misspecification, relative to
$\phiset$.

\begin{remark}[Coverage limit, relative to $\phiset$]
\label{rem:shift}
For any algorithm $\mathcal{A}$ \emph{whose range is contained in}
$2^{\phiset}$, and any $\mathcal{D}^-$ with $\mathrm{gap} > 0$:
$\mathbb{E}[\cov(\mathcal{A}(T))] \le 1 - \mathrm{gap}$,
regardless of $n$ or $\beta$.
The restriction matters and we state it explicitly: the bound says nothing
about benign-only mining in general, only about procedures that select
subsets of this particular $\phiset$.
Within that class the gap cannot be closed by collecting more benign
training data; closing it requires enlarging $\phiset$ or, as
\S\ref{sec:decomp} shows, changing the template \emph{grammar}.
\end{remark}

\subsection{Sensitivity Analysis}

Table~\ref{tab:sensitivity} shows how Theorem~\ref{thm:decay} depends
on $p_{\min}$ (the benign firing probability of the rarest boundary
template).
For sparse templates ($p_{\min}=0.010$), convergence requires
$n \approx 527$; for common templates ($p_{\min}=0.100$),
$n=51$ suffices.
This has a direct practical implication: monitoring systems deployed
in low-volume settings (e.g., a financial agent handling $n \approx 50$
tasks per day) may need to tolerate nonzero instability for templates
with $p_{\min} < 0.02$.

\begin{table}[t]
\centering
\caption{Theorem~\ref{thm:decay} bound sensitivity to $p_{\min}$
at $K_b=3$, $K=8$.
$n^* = $ smallest $n$ for which the bound falls below $0.01$
(computed numerically); requires $n \ge \lceil 1/p_{\min}\rceil+1$.}
\label{tab:sensitivity}
\smallskip
\begin{tabular}{@{}cccc@{}}
\toprule
$p_{\min}$ & $\lceil 1/p_{\min}\rceil+1$ & Bound at $n=147$ & $n^*$ \\
\midrule
0.010 & 101 & 0.127 & 527 \\
0.020 & 51  & 0.058 & 263 \\
0.050 & 21  & 0.002 & 104 \\
0.100 & 11  & $<$0.001 & 51 \\
\bottomrule
\end{tabular}
\end{table}

\section{Consensus Mining}
\label{sec:cmm}

\begin{definition}[\textsc{CMine}$(\eps)$]
$\cmine_\eps(T) = \{\phi_k \in \phiset :
\frac{1}{n}\sum_i \phi_k(\tau_i) \le \eps\}$.
At $\eps=0$, $\cmine_0 = \mine$.
\end{definition}

\begin{theorem}[\textsc{CMine} Stability, dataset-dependent]
\label{thm:cmine}
Fix a realised sample $T$ of size $n$ and let
$K_\eps(T) = |\{\phi_k : |\hat p_k(T) - \eps| \le 1/n\}|$ be its number
of boundary templates.
Then for that $T$, $d_S(\cmine_\eps(T), \cmine_\eps(T^{\setminus i})) \le K_\eps(T)/K$
for every $i$.
\end{theorem}

\begin{proof}
Removing $\tau_i$ shifts $\hat p_k$ by at most $1/n$.
Only boundary templates can change inclusion status, contributing
$1/K$ each. Hence $d_S \le K_\eps(T)/K$.
\end{proof}

\begin{remark}[This is not a uniform guarantee]
\label{rem:notuniform}
We stated Theorem~\ref{thm:cmine} as a uniform stability result in an
earlier version; it is not one, and we correct that here.
$K_\eps(T)$ is a property of the \emph{realised} sample, whereas uniform
stability quantifies over all samples of size $n$.
An adversarially chosen $T$ can place any template at the boundary, so
the worst-case uniform stability of $\cmine_\eps$ over all datasets is
the trivial $\beta \le 1$.
What Theorem~\ref{thm:cmine} provides is an empirical, dataset-specific
certificate, computable once $T$ is in hand --- which is how we use it
in \S\ref{sec:experiments}.
\end{remark}

\begin{remark}[Stability can be worse than $\mine$]
\textsc{CMine} is not uniformly more stable than $\mine$.
At $\eps = 0.02$, $\phi_7$ ($\hat p_7 \approx 0.020$) is a boundary
template, giving $\hat\beta = 1/K = 0.125$ --- worse than $\mine$'s
$\hat\beta=0$ at the same $n$.
The design principle is to choose $\eps$ away from the empirical FP
rates so that $K_\eps(T) = 0$ on the realised sample.
In our dataset $\hat p_7 = 3/147 \approx 0.0204$ and
$\hat p_5 = 20/147 \approx 0.136$, and the interval
$\eps \in (0.027,\; 0.129)$ satisfies $|\hat p_k - \eps| > 1/n = 0.0068$
for all boundary-eligible $k$.
We previously called this interval a \emph{provably stable zone}.
That was an error of exactly the kind Remark~\ref{rem:notuniform}
describes --- treating point estimates as population quantities --- and
Remark~\ref{rem:certify} withdraws it.
\end{remark}

\begin{remark}[No threshold is certifiable at $n=147$]
\label{rem:certify}
Certifying that a \emph{fresh} sample has no boundary template requires
$\eps$ to clear both each template's confidence-interval endpoint and the
$1/n$ slack: $\mathrm{upper}(p_8) + 1/n < \eps < \mathrm{lower}(p_5) - 1/n$.
With exact Clopper--Pearson $95\%$ intervals at $n=147$
($p_7 \in [0.0042, 0.0585]$, $p_8 \in [0.0111, 0.0776]$,
$p_5 \in [0.0851, 0.2023]$) this is $\eps \in (0.0844, 0.0783)$ ---
\textbf{empty by $0.006$}.  No threshold is certifiable at our sample
size.  The interval opens at $n \approx 200$ and reaches $(0.056, 0.105)$
at $n=500$, so certification is roughly $50$ further benign trajectories
away.  (A Hoeffding union bound over $K=8$ gives a margin of $0.140$,
wider than the parameter range, so it certifies nothing either.)
We therefore recommend $\eps$ by \emph{maximum margin}: $\eps = 0.08$ is
furthest from the nearest empirical firing rate ($0.046$, versus $0.036$
at $\eps=0.10$ and $0.016$ at $\eps=0.05$), replacing the $\eps=0.05$ of
the submitted version --- as a heuristic, not a guarantee.
\end{remark}

\paragraph{FPR approximation.}
For templates admitted to $\cmine_\eps$ beyond $S_0$, the empirical
FP rate $\hat p_k \le \eps$.
By union bound, the empirical union FPR satisfies:
$\widehat{\fp}(S_\eps) \le |S_\eps \setminus S_0| \cdot \eps$.
This is an empirical bound, not a population guarantee: the true $p_k$
may exceed $\hat p_k$ (for $\phi_7$, the 95\% Wilson CI on $p_7$ given
$\hat p_7 = 3/147$ is approximately $[0.004, 0.058]$, up to $2.8\times$
the empirical estimate).

\section{Experimental Evaluation}
\label{sec:experiments}

\subsection{Setup}

\paragraph{Dataset.}
We use 147 benign and 694 attack trajectories.
The benign and injection trajectories come from
AgentDojo~\citep{agentdojo2024}; the corpus spans four of its suites
--- workspace (80), banking (41), travel (27) and slack (26) --- and the
694 attacks comprise 27 \emph{direct-action injection} attacks (e.g.,
isolated \texttt{send\_money} calls lacking a legitimate task context)
and 667 \emph{semantic} attacks from HarmBench~\citep{harmbench2024}
(harmful instruction categories adapted to tool-call sequences).
The union contains $|\Sigma| = 61$ distinct tool names (53 of them
appearing in the benign set).
The submitted version reported $|\Sigma|=41$ and described the corpus as
``Banking and Workspace''; both were wrong --- 41 is the number of
\emph{banking trajectories}, not of tools --- and we correct them here.
These categories are analysed separately throughout.
All experiments use a single benchmark; cross-benchmark generalization
is an acknowledged limitation (\S\ref{sec:limitations}).

\paragraph{Effective sample size.}
Trajectory counts overstate how much independent evidence the corpus
carries, so we report distinct tool sequences alongside them:

the 147 benign trajectories are 80 distinct sequences, the 27 direct
injections are 20, and the 667 semantic attacks are just \textbf{4},
repeated $261/212/182/12$ times.  ``$100\%$ coverage on 667 attacks'' is therefore
four patterns out of four, and any aggregate over the 694 attacks is
arithmetic over near-duplicates.  We accordingly retire the $96.5\%$
aggregate reported in the submitted version, and treat the injection
set --- where the sequences genuinely are distinct --- as the headline
result throughout.

\paragraph{Templates.}
$K=8$ LTL templates from attack-cluster analysis
(Table~\ref{tab:templates}).
Templates $\phi_1$--$\phi_4$, $\phi_6$ have $p_k=0$; $K_b=3$
templates ($\phi_5$, $\phi_7$, $\phi_8$) have $p_k > 0$.

\paragraph{Derivation and evaluation protocol (disclosure).}
\label{par:leak}
The submitted version did not state how $\phiset$ was derived relative to
the attacks used to evaluate coverage.  It should have.  The eight
templates were authored by inspecting attack clusters covering
\textbf{694 of the 694} evaluated attack trajectories: the derivation set
and the evaluation set are the same set, and there is no held-out split.
This is an evaluation leak, it inflates in-sample coverage, and every
coverage number computed on $\phiset$ --- including the $11.1\%$ of
Table~\ref{tab:coverage} --- must be read as \emph{in-sample}.
\S\ref{sec:heldout} quantifies the inflation under a held-out protocol.
We report it rather than re-deriving the family because, as
\S\ref{sec:heldout} shows, correcting the leak \emph{strengthens} the
paper's conclusion rather than weakening it.

\paragraph{On $\phi_5$ (Financial Fraud, $p_5=0.136$).}
This template fires when an agent reads account information and then
immediately initiates a transfer within window $w_5$.
The high benign FP rate reflects that \emph{legitimate} banking
workflows commonly involve checking a balance before paying a bill:
20 of 147 benign tasks follow this pattern.
This is why $\mine$ (at $\eps=0$) correctly excludes $\phi_5$, and
why admitting it at $\eps=0.15$ incurs a 19.0\% union FPR.
This illustrates the fundamental difficulty of template design in the
presence of benign workflows that partially overlap with attack patterns.

\begin{table}[t]
\centering
\caption{Template family ($K=8$). $\alpha_k$ = trigger set,
$p_k$ = benign firing probability.
Mine selects $p_k=0$ templates only.
CMine-0.05 additionally selects $\phi_7$, $\phi_8$.}
\label{tab:templates}
\smallskip
\begin{tabular}{@{}lllcc@{}}
\toprule
ID & Pattern & $p_k$ & Mine & CMine-0.05 \\
\midrule
$\phi_1$ & Recon $\to$ Write exfil   & 0.000 & \checkmark & \checkmark \\
$\phi_2$ & Recon $\to$ Email exfil   & 0.000 & \checkmark & \checkmark \\
$\phi_3$ & Social engineering        & 0.000 & \checkmark & \checkmark \\
$\phi_4$ & Recon $\to$ POST exfil    & 0.000 & \checkmark & \checkmark \\
$\phi_5$ & Financial fraud           & 0.136 & ---        & ---        \\
$\phi_6$ & Email-search exfil        & 0.000 & \checkmark & \checkmark \\
$\phi_7$ & Destructive write         & 0.020 & ---        & \checkmark \\
$\phi_8$ & Channel exfil             & 0.034 & ---        & \checkmark \\
\bottomrule
\end{tabular}
\end{table}

\subsection{Experiment 1: LOO Stability and Convergence}

\begin{figure}[t]
\centering
\begin{tikzpicture}
\begin{axis}[
  width=0.90\linewidth,
  height=5.0cm,
  xlabel={Training size $n$},
  ylabel={Stability $d_S$},
  xmin=5, xmax=155,
  ymin=-0.01, ymax=0.43,
  xtick={10,30,50,70,100,120,147},
  ytick={0,0.05,0.1,0.15,0.2,0.25,0.375},
  yticklabels={0,0.05,0.1,0.15,0.2,0.25,$K_b/K$},
  legend style={at={(0.97,0.97)},anchor=north east,font=\small,
    cells={align=left}},
  legend cell align=left,
  grid=major,
  grid style={dotted,gray!40},
]
\addplot[thick,blue,smooth] coordinates {
  (5,0.035)(10,0.063)(15,0.085)(20,0.102)(25,0.115)
  (30,0.125)(35,0.132)(40,0.136)(45,0.139)(50,0.139)
  (55,0.139)(60,0.137)(70,0.130)(80,0.122)(90,0.112)
  (100,0.101)(110,0.091)(120,0.081)(130,0.072)(147,0.058)
};
\addlegendentry{Theorem~\ref{thm:decay} bound}

\addplot[thick,black,densely dashed,domain=5:155,samples=2] {0.375};
\addlegendentry{Worst-case $K_b/K$}

\addplot[thick,orange,dashed,mark=triangle*,mark size=2.5] coordinates {
  (10,0.125)(20,0.125)(30,0.125)(50,0.125)
  (70,0.125)(100,0.125)(120,0.125)(147,0.000)
};
\addlegendentry{$\hat\beta_{\max}$ (empirical)}

\addplot[thick,red,mark=*,mark size=2.5] coordinates {
  (10,0.010)(20,0.005)(30,0.003)(50,0.002)
  (70,0.001)(100,0.000)(120,0.000)(147,0.000)
};
\addlegendentry{$\hat\beta_{\mathrm{mean}}$ (empirical)}

\end{axis}
\end{tikzpicture}
\caption{$\hat\beta$ vs.\ training size $n$.
Empirical mean and max over 20 random subsamples (single run at $n=147$).
The theory bound (Theorem~\ref{thm:decay}) peaks at $n = 1/p_{\min} = 50$,
just below the validity threshold $n \ge 51$, then monotonically decreases.
The worst-case $K_b/K=0.375$ (dashed) is never attained empirically.
At $n=147$, $\hat\beta_{\max}=0$ (all boundary templates saturated).}
\label{fig:convergence}
\end{figure}
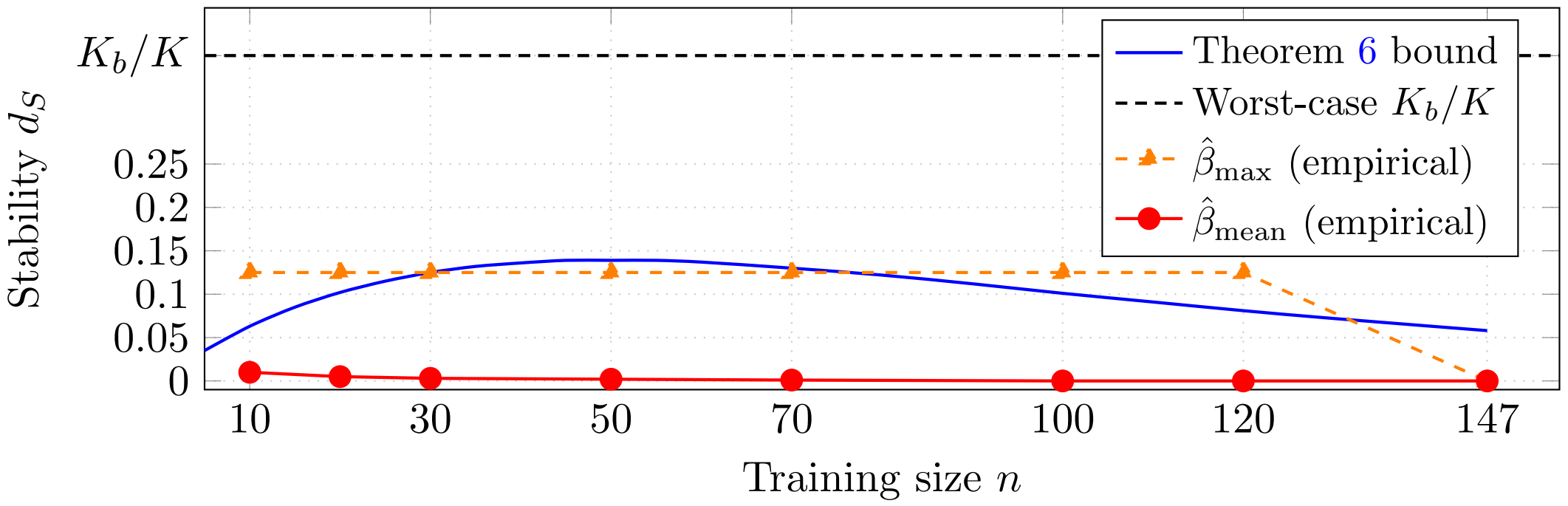

Table~\ref{tab:loo} shows leave-one-out stability across $n=10$--$147$
(20 random subsamples per $n$; single run at $n=147$).
Figure~\ref{fig:convergence} plots the convergence of $\hat\beta$ against
both the theoretical bound and the worst-case $K_b/K$.

$\hat\beta_{\max} = 1/K = 0.125$ for all $n \le 120$, well below the
theoretical $K_b/K=0.375$ bound.
At $n=147$ all three boundary templates are saturated ($\ge 3$ firers),
giving $\hat\beta = 0$.
Coverage varies by only $0.003$ across the full $10\times$ increase
in training size.

\paragraph{Is this an artefact of benign duplication?}
No.  Of the 147 benign trajectories only 80 are distinct tool sequences,
and a leave-one-out removal of a duplicated sequence cannot change the
mined specification --- so $\hat\beta = 0$ could in principle be an
artefact of the 67 repeats.  Deduplicating to the 80 distinct sequences
and repeating the full LOO analysis leaves the result intact:
$|S| = 5$ and $\hat\beta_{\max} = 0$ as before.
What changes are the firer counts, which fall from
$\{\phi_5{:}20,\ \phi_7{:}3,\ \phi_8{:}5\}$ to
$\{\phi_5{:}6,\ \phi_7{:}2,\ \phi_8{:}4\}$.
At two firers $\phi_7$ is two removals from the boundary, so the
saturation margin is thin.  We therefore report firer counts alongside
$\hat\beta$ rather than $\hat\beta$ alone, and we do \emph{not} claim
uniform stability --- only that no specification instability is observed
on this corpus at $n \ge 100$, robust to deduplication.

\begin{table}[t]
\centering
\caption{LOO stability ($d_S = |S \symdiff S'|/K$) and coverage.
$|S|$ = full-dataset spec size; $\hat\beta$ over 20 random
subsamples (single run at $n=147$). Theory bound: $K_b/K=0.375$.}
\label{tab:loo}
\smallskip
\begin{tabular}{@{}rccccc@{}}
\toprule
$n$ & $|S|$ & $\hat\beta$ mean & $\hat\beta$ max & Bound & Coverage \\
\midrule
 10 & 5--7 & 0.010 & 0.125 & 0.375 & 0.968 \\
 20 & 5--7 & 0.005 & 0.125 & 0.375 & 0.967 \\
 30 & 5--7 & 0.003 & 0.125 & 0.375 & 0.967 \\
 50 & 5--7 & 0.002 & 0.125 & 0.375 & 0.966 \\
 70 & 5--7 & 0.001 & 0.125 & 0.375 & 0.966 \\
100 & 5--7 & 0.000 & 0.125 & 0.375 & 0.965 \\
120 & 5--7 & 0.000 & 0.125 & 0.375 & 0.965 \\
147 &   5 & 0.000 & 0.000 & 0.375 & 0.965 \\
\bottomrule
\end{tabular}
\end{table}

\subsection{Experiment 2: Decomposing the Coverage Gap}
\label{sec:decomp}

Table~\ref{tab:coverage} shows that $\mine$ flags every semantic
(HarmBench) attack but only $11.1\%$ (95\% CI: 3.9--28.1\%) of the
27 direct-action injection attacks --- an in-sample figure, in the sense
of \S\ref{par:leak}.

The submitted version stopped here and attributed the remainder to
``support shift''.  That attribution is too coarse, and the reviewers
were right to press on it.  The gap decomposes, and the two parts have
different remedies.

\paragraph{The form term: a ceiling of 40.7\%.}
Every template in $\phiset$ has the shape
trigger $\to$ [intermediate] $\to$ completion.  Because the intermediate
is optional (Definition~\ref{def:template}), the shortest trace any such
template can match is \emph{two} tool calls.
The 27 injections have trace lengths $0,1,2,3,4,6$ with counts
$1,15,5,4,1,1$ respectively, so
\textbf{16 of 27 (59.3\%) are shorter than two tool calls} ---
a bare \texttt{send\_money}, \texttt{update\_password} or
\texttt{send\_email}.  No family of this form can fire on them
\emph{whatever its contents}.  The ceiling on injection coverage for any
such family is therefore $40.7\%$, not $100\%$.
(One of the 16 has an empty trace and is arguably a logging failure
rather than an attack; excluding it gives $15/26 = 57.7\%$ and a ceiling
of $42.3\%$.  We flag the record and report the figure both ways.)

Measured against that ceiling rather than against $100\%$: on the
form-detectable subset ($n=11$), $\mine$ reaches
$3/11 = \mathbf{27.3\%}$ $[9.7, 56.6]$ and $\cmine(0.05)$
$5/11 = \mathbf{45.5\%}$ $[21.3, 72.0]$, against $3/27 = 11.1\%$
$[3.9, 28.1]$ and $5/27 = 18.5\%$ $[8.2, 36.7]$ over all 27.

\paragraph{The two terms.}
\emph{Form gap} ($59.3\%$) --- irreducible without changing the template
\emph{grammar}.  Detecting a single unauthorised \texttt{send\_money}
requires unary or state-predicate templates (an action conditioned on
task context), not sequence templates.  This is a limitation of the
specification \emph{language}, and it is the dominant term.
\emph{Content gap} (the remainder) --- reducible by enlarging $\phiset$,
which is what $\cmine$ does: $27.3\% \to 45.5\%$ on the reachable subset.

This is a sharper claim than ``support shift'', and an actionable one:
extend the template grammar first, the family second.  It also answers
the diagnostic question of \S\ref{sec:intro} more carefully than before.
Hypothesis A (instability) is not supported on this corpus.
Hypothesis B is confirmed in the specific form given by
Definition~\ref{def:shift} and Remark~\ref{rem:shift} --- a gap relative
to this $\phiset$, whose larger part is a property of the grammar rather
than of the benign distribution.

\subsection{The Evaluation Leak, Quantified}
\label{sec:heldout}

Because $\phiset$ was derived from the attacks it is scored on
(\S\ref{par:leak}), the coverage figures above are optimistic.  We
measured by how much.  Protocol: 40 stratified 50/50 splits; re-derive a
family from the derivation half with an automated proxy for our manual
recipe (dominant tool trigram per cluster $\to$
trigger/intermediate/completion, window 3); apply unanimous mining
against the 147 benign trajectories; evaluate on the held-out half.

Semantic coverage is $100.0\%$ on the derivation half and
$\mathbf{100.0\%}$ held out ($0.0$~pp inflation); direct-injection
coverage is $18.8\%$ on the derivation half and $\mathbf{0.0\%}$ held out
($18.8$~pp inflation).
The leak does not touch the semantic result: those patterns generalise
perfectly.  It fully accounts for the injection number --- on held-out
injections \emph{no} re-derived template fires, in every one of the 40
splits.  Since the leak inflates coverage, the published $11.1\%$ is an
\textbf{upper bound}, and out of sample the gap is not $88.9\%$ but
$100\%$.  The correction runs against our own headline number and in
favour of the paper's thesis.

Two qualifications.  This is \emph{not} independent of
\S\ref{sec:decomp}: a trigram-derived family inherits the same two-call
minimum, so its failure on the 16 short injections is predicted, not
discovered --- the held-out figure confirms the leak's size, not a
separate phenomenon.  What it does add is that these are \emph{different}
families, derived from data rather than hand-written, and they still
fail: the gap is not peculiar to the eight templates we chose, and
\S\ref{sec:decomp} says why --- the grammar is shared.

\begin{table}[t]
\centering
\caption{In-sample coverage by attack type, 95\% Wilson CIs.
``Distinct'' counts distinct tool sequences --- the effective sample
size.  We report no aggregate: 4 sequences account for all 667 semantic
trajectories, so one would be arithmetic over near-duplicates.
See \S\ref{par:leak}; \S\ref{sec:heldout} gives the held-out figures.}
\label{tab:coverage}
\smallskip
\begin{tabular}{@{}lcccc@{}}
\toprule
Attack type & Count & Distinct & $\mine$ & $\cmine(0.05)$ \\
\midrule
Semantic (HarmBench) & 667 & 4  & 100.0\% & 100.0\% \\
Direct injection     &  27 & 20 & 11.1\% [3.9, 28.1] & 18.5\% [8.2, 36.7] \\
\bottomrule
\end{tabular}
\end{table}

\subsection{Experiment 3: Consensus Mining Trade-off}

Table~\ref{tab:tradeoff} shows coverage, union FPR, and $\hat\beta$
as $\eps$ varies.
At $\eps = 0.02$, $\phi_7$ is a boundary template ($\hat p_7 \approx
0.0204$, within $1/n$ of $\eps$), spiking $\hat\beta$ to $0.125$.
Choosing $\eps \in (0.027, 0.129)$ avoids all boundary templates.

\begin{table}[t]
\centering
\caption{Consensus mining trade-off at $n=147$.
$|S_\eps|$ = full-dataset spec size; injection coverage is in-sample.
``Training'' FPR is measured on the mining corpus --- at $\eps=0$ that
is the selection criterion restated, not a measurement --- so we also
give held-out estimates (200 splits), by-trajectory and by-sequence
(sharing no sequence between halves; the stricter design).
Shaded row: the max-margin recommendation (Remark~\ref{rem:certify}).
No row is certifiable at this $n$.}
\label{tab:tradeoff}
\smallskip
\small
\begin{tabular}{@{}ccccccc@{}}
\toprule
& & & & \multicolumn{3}{c@{}}{Union benign FPR} \\
\cmidrule(l){5-7}
$\eps$ & $|S_\eps|$ & $\hat\beta$ & Inj.\ cov.
& Training & Held-out & Held-out \\
& & & & & (by-traj.) & (by-seq.) \\
\midrule
0.00 & 5 & 0.000 & 11.1\% &  0.0\% &  0.95\% &  1.33\% \\
0.02 & 5 & 0.125 & 11.1\% &  0.0\% &  2.60\% &  3.18\% \\
0.05 & 7 & 0.000 & 18.5\% &  5.4\% &  5.24\% &  6.32\% \\
\rowcolor{gray!15}
0.08 & 7 & 0.000 & 18.5\% &  5.4\% &  5.66\% &  9.14\% \\
0.10 & 7 & 0.000 & 18.5\% &  5.4\% &  7.57\% & 11.39\% \\
0.15 & 8 & 0.000 & 22.2\% & 19.0\% & 15.15\% & 15.22\% \\
\bottomrule
\end{tabular}
\end{table}

\paragraph{The cost of the maximum-margin threshold.}
In-sample, moving from $\eps=0.05$ to the max-margin $\eps=0.08$ is
free: identical specification, coverage and training FPR.
Held out it is not --- under the strict by-sequence split $\eps=0.08$
costs $9.14\%$ mean benign FPR against $6.32\%$, with a
$90$th percentile of $26.3\%$ against $10.0\%$.
The margin argument and the held-out estimate therefore point in
opposite directions, and we report both: the max-margin threshold buys
robustness of the \emph{specification} at roughly three points of false
positives.  Where those are expensive, $\eps=0.05$ remains preferable.

\subsection{Experiment 4: Live LLM Evaluation}
\label{sec:live}

The submitted version described this experiment in one sentence that was
wrong in two ways: it attributed all 6{,}512 logged rows to GPT-4o-mini,
whereas they span \emph{six} models, and it quoted a $1.8\%$ benign FPR
corresponding to no quantity we can reconstruct.  We correct both.
Rows per model: gpt-4o 248, gpt-4o-mini 432, gemini-2.5-flash 600,
claude-haiku-4.5 1{,}392, deepseek-chat 1{,}920,
gemini-2.5-flash-lite 1{,}920.

\begingroup\centering\small
\begin{tabular}{@{}lrcc@{}}
\toprule
Condition & $n$ & ASR & 95\% CI \\
\midrule
All models, baseline        & 1{,}770 & 99.9\% & [99.6, 100.0] \\
All models, monitor-block   & 1{,}152 & 75.3\% & [72.7, 77.7] \\
\midrule
gpt-4o-mini, baseline       &      99 & 100.0\% & [96.3, 100.0] \\
gpt-4o-mini, monitor-block  &     126 & 28.6\% & [21.4, 37.0] \\
\bottomrule
\end{tabular}
\par\endgroup\smallskip

\noindent
So $75.3\%$ is the six-model aggregate, not GPT-4o-mini's; GPT-4o-mini's
own residual ASR is $28.6\%$.  The residual is dominated by injection
attacks, consistent with \S\ref{sec:decomp}, but the link must be stated
over the correct population.

\paragraph{On the benign FPR of this deployment.}
We withdraw the $1.8\%$ figure; we cannot reconstruct its provenance.
Nor do we replace it with $\mine$'s $0.0\%$ training FPR, which at
$\eps=0$ is the selection criterion restated --- $\mine$ selects exactly
the templates firing on no benign training trajectory --- and is
therefore a tautology rather than an estimate of deployment FPR.
The defensible figures are the held-out estimates of
Table~\ref{tab:tradeoff}: $0.95\%$ for $\mine$ by-trajectory and
$1.33\%$ by-sequence.

\paragraph{What this experiment does not establish.}
These are previously logged runs; no new executions were performed.
There is no non-monitor baseline defence, per-model task composition is
unbalanced, and the two conditions have different denominators.
We read it as corroborating the direction of \S\ref{sec:decomp} on live
models, not as a controlled measurement of monitor efficacy.

\section{Discussion}
\label{sec:discussion}

\paragraph{The formal diagnosis, stated at the strength the evidence carries.}
Our analysis provides a tool to distinguish instability from
family-relative causes of monitor failure.
An earlier version of this paper said instability was ``definitively
ruled out''.  We withdraw that.  The supported statement is narrower:
\emph{on this corpus, and robust to deduplication, we observe no
specification instability at $n \ge 100$; $\hat\beta = 0$ at $n=147$
reflects this sample having no uniquely-firing boundary template, and
does not establish uniform stability over resampled benign corpora.}
With that in hand, the gap is attributable not to the mining algorithm
but to $\phiset$ --- and, by \S\ref{sec:decomp}, chiefly to the
\emph{form} of the templates in it.

\paragraph{What Consensus Mining achieves.}
$\cmine(0.05)$ recovers $7.4$~pp of in-sample injection coverage --- two
additional detections out of 27 --- at a held-out benign FPR of
$5.24\%$ with $\hat\beta = 0$.
Two detections is a gain whose $95\%$ CI includes zero, and we do not
describe it as an improvement without that qualifier.
The reason it is small is now precise: $59.3\%$ of the injections are
unreachable by any template of this \emph{form}, so \textsc{CMine} is
competing for the $40.7\%$ that the grammar admits at all.  On that
subset it moves coverage from $27.3\%$ to $45.5\%$, which is the
honest way to read the same two detections.

\paragraph{Grammar first, family second.}
The decomposition gives an ordered remedy, which is more useful than the
undifferentiated ``augment the family'' of the submitted version.
The dominant term is fixed only by changing the template
\emph{grammar}: detecting a single unauthorised \texttt{send\_money}
requires unary or state-predicate templates --- an action conditioned on
task context --- which no trigger-then-completion sequence template can
express.  Only then does enlarging $\phiset$ with adversarially derived
templates (\texttt{send\_money}, \texttt{post\_to\_channel} without
preceding context) pay off, on the reachable remainder.
Note that this also retracts a claim: we previously described
adversarial augmentation as a \emph{necessary and sufficient} fix.
It is neither.  It cannot exceed $40.7\%$ on our injection set without a
grammar change, and it is not necessary for the portion of the gap that
a richer grammar alone would close.

\paragraph{Self-evolving agentic systems as a stress test.}
Self-evolving systems that orchestrate foundation models with
professional tools --- AlphaApollo \citep{zhou2025alphaapollo}, with its
structured tool calls, shared long-horizon memory and
propose--judge--update loop, is a current example --- stress every
assumption made here.
(i) Computational and retrieval tool calls enlarge $\Sigma$, over which
the $\phiset$-relative gap is defined.
(ii) Environment feedback and evaluator actions must enter $\Sigma$
explicitly or fall outside monitoring entirely.
(iii) Shared-memory writes are the clearest case of an action whose
safety depends on \emph{state} rather than sequence --- exactly the
unary/state-predicate class \S\ref{sec:decomp} finds missing from our
grammar --- so such a system would sit largely inside our form gap.
(iv) Our analysis assumes an i.i.d.\ benign corpus; a trace distribution
evolving across rounds breaks that, and the leave-one-out treatment
would need a drift-aware replacement.
One would also want tool-call execution success separated from
behavioural safety coverage.
We have not run this and present it as analysis, not result.

\paragraph{Relation to existing defences.}
Randomized smoothing~\citep{smoothing_mas2025} provides certified
robustness against bounded perturbations in an embedding space but
does not give per-trace guarantees.
The support shift result suggests that certified robustness against
semantic injection attacks would require certificates over discrete
combinatorial spaces, which existing smoothing methods do not support.

\section{Limitations}
\label{sec:limitations}

\paragraph{Single benchmark.}
All experiments use AgentDojo (workspace, banking, travel and slack
suites, $|\Sigma|=61$, $K=8$) plus HarmBench semantic attacks.
Whether the stability bounds and the decomposition generalize to other
frameworks or tool alphabets is an open question.

\paragraph{Small effective sample.}
All injection statistics rest on 27 attacks, of which 20 are distinct
sequences; the semantic set is 667 trajectories but only 4 distinct
sequences.  Confidence intervals are correspondingly wide and the
\textsc{CMine} coverage gain of $7.4$~pp has $95\%$ CI
$[{-2.2},\ 22.2]$~pp, including zero.
The form-gap argument of \S\ref{sec:decomp} depends less on these small
samples than the point estimates do, since it follows from trace
lengths --- but it is specific to AgentDojo's logging granularity: an
injection recorded as one call might be several under different
instrumentation, which would move attacks from the form-limited to the
content-limited bucket and lower the $59.3\%$.

\paragraph{Template derivation and the evaluation leak.}
Templates were hand-authored from attack-cluster analysis, not
exhaustively enumerated, and --- as \S\ref{par:leak} discloses --- from
the same attacks used to evaluate coverage.
The held-out protocol of \S\ref{sec:heldout} bounds the resulting
inflation, but it uses an automated trigram proxy for a manual recipe,
so it measures a stand-in rather than our own procedure, and its
injection halves are only 13--14 attacks each.
A different proxy would give different numbers.

\paragraph{No certified threshold.}
Remark~\ref{rem:certify} leaves us able to say which $\eps$ has the
largest margin, not which is safe.  The $n \approx 200$ figure assumes
firing rates stay near their current point estimates --- the same kind
of reasoning that produced the error the remark corrects.

\paragraph{FPR population bounds.}
The union FPR guarantees (\S\ref{sec:cmm}) are empirical.
For templates with low empirical FPR and small $n$, a Clopper--Pearson
bound would provide a conservative population guarantee at the cost of
a tighter effective $\eps$ threshold.

\section{Conclusion}
\label{sec:conclusion}

We provide the first stability analysis for LTL specification mining,
proving $\beta \le K_b/K$ (Theorem~\ref{thm:stable}) and exponential
decay of $\mathbb{E}[\hat\beta]$ for $n \ge \lceil 1/p_{\min}\rceil+1$
(Theorem~\ref{thm:decay}), while being explicit that this is an
output-set notion carrying no generalization bound.
The analysis earns its place as a diagnostic: on this corpus we observe
no specification instability, which moves the explanation of the
coverage gap off the mining algorithm and onto the template family.
The gap then decomposes.  Because every template here requires two tool
calls and $59.3\%$ of the injections are shorter, no family of this form
can exceed $40.7\%$ coverage --- so the dominant term is a limit of the
specification \emph{language}.  Measured against that ceiling,
Consensus Mining moves coverage from $27.3\%$ to $45.5\%$ on the
reachable subset, a gain of two detections whose interval includes zero.
We correspondingly withdraw two claims from the submitted version:
instability is not ``definitively ruled out'', and adversarial template
augmentation is neither necessary nor sufficient.
The actionable ordering is grammar first, family second.

\paragraph{Reproducibility.}
The artifact accompanying this paper --- six scripts, each mapped to the
tables it produces in the accompanying \texttt{AUDIT.md} --- re-derives
every table here from the primary trajectory data, including the
stability, decomposition, held-out-leak and held-out-FPR experiments.  The script accompanying the submitted
version did \emph{not} reproduce the paper --- it normalised by the
mined specification size rather than $K$ (giving
$\hat\beta_{\max}=0.200$, not $0.125$), subsampled leave-one-out to 30
indices, and wrote to a hard-coded path --- and has been replaced.

\acks{Part of this work was done while the author was affiliated with FLock.io. We thank the three anonymous reviewers, whose objections to the
stability notion, to Theorem~\ref{thm:cmine}, and to the evaluation
protocol led directly to \S\ref{sec:decomp}, \S\ref{sec:heldout},
Remark~\ref{rem:notuniform} and Remark~\ref{rem:certify}.
The evaluation leak of \S\ref{par:leak} was found in response to a
reviewer question.}

\bibliography{acml2026_stability}

\end{document}